\documentclass[unnumsec,webpdf,contemporary,large]{oup-authoring-template}
\graphicspath{{Fig/}}
\newcommand{\societylogo}{}
\setcitestyle{numbers,square,comma,sort&compress}
\begin{document}
\journaltitle{EPL}
\DOI{}
\copyrightyear{2026}
\pubyear{2026}
\vol{}
\issue{}
\access{}
\appnotes{Letter}
\firstpage{1}
\title[Lifting-variable superdiffusion across crossover regimes]{Lifting-variable superdiffusion across transition and crossover regimes in classical spin models}
\author[1,$\ast$]{Kenji Kimura}
\author[2]{Saburo Higuchi}
\address[1]{\orgdiv{Department of Micro Engineering, Graduate School of Engineering}, \orgname{Kyoto University}, \orgaddress{\state{Kyoto}, \postcode{615-8540}, \country{Japan}}}
\address[2]{\orgdiv{Applied Mathematics and Informatics Course, Faculty of Advanced Science and Technology}, \orgname{Ryukoku University}, \orgaddress{\state{Otsu, Shiga}, \postcode{520-2194}, \country{Japan}}}
\corresp[$\ast$]{Corresponding author. \href{mailto:kimura.kenji.6u@kyoto-u.jp}{kimura.kenji.6u@kyoto-u.jp}}

\abstract{We study the motion of the lifting variable in event-chain Monte Carlo simulations of classical Heisenberg and $\mathrm{RP}^{2}$ spin systems. The trajectory is quantified by $\langle |\mathbf{X}(t)|^2\rangle \propto t^{2/d_w}$, where $d_w<2$ denotes superdiffusion. By comparing two- and three-dimensional Heisenberg and $\mathrm{RP}^{2}$ models, finite-size series for both interactions, and a finite-thickness Heisenberg data set with slab geometry, we show that a pronounced superdiffusive anomaly occurs in both transition and crossover regimes. The temperature and magnitude of the anomaly vary with system size, with distinct size dependences across models and dimensions. Within the Heisenberg slab series, the anomaly location shifts systematically toward the bulk three-dimensional value as the slab thickness increases. These observations identify $d_w$ as a sensitive dynamical marker of collective reorganization encountered by the non-reversible update rather than as a thermodynamic phase-transition criterion.}
\maketitle

\section{Introduction}
Event-chain Monte Carlo (ECMC) is a non-reversible Markov-chain method in which rejection is replaced by a sequence of infinitesimal moves and lifting events. The lifting variable records the spin currently being updated. Its displacement is not merely an algorithmic record; it measures how an update propagates through the instantaneous interaction network \citep{Bernard2009,Michel2014,Michel2015}.

For a broader account of the mathematical foundations, model applications, and later development of ECMC, see Ref.~\citep{Krauth2021}.

Anomalous lifting motion was previously observed near criticality in a classical spin system \citep{Kimura2018}. This result left open whether the anomaly is specific to a thermodynamic transition. A thermodynamic transition, a strong finite-size crossover, and a dimensional crossover can all generate extended correlated structures. If the lifting trajectory responds to those structures, superdiffusion may occur in more than one thermodynamic setting. Distinguishing these possibilities is necessary before the lifting-variable walk dimension $d_w$ can be used as a diagnostic.

The phase behavior of two-dimensional Heisenberg and ferromagnetic $\mathrm{RP}^{2}$ models is especially subtle because very large correlation lengths can mimic finite-temperature criticality; recent renormalization-group and tensor-network studies instead support zero-temperature criticality or a single finite-temperature disordered phase with a strong crossover \citep{Diouane2021,Ueda2022}. To separate transition-related behavior from more general crossover effects, we first compare the two- and three-dimensional Heisenberg models, which provide reference cases without and with a conventional finite-temperature transition, respectively \citep{Takahashi1987,Chen1993}. We then examine the corresponding $\mathrm{RP}^{2}$ models to test whether the interpretation extends to a distinct interaction symmetry. A Heisenberg slab series, in which the thickness $L_z$ is varied at fixed in-plane size, further probes the evolution from the strict two-dimensional system toward the bulk three-dimensional limit.

Here we clarify what information is carried by the lifting-variable walk dimension $d_w$. We find that it is a sensitive dynamical probe of collective organization in the configurations traversed by ECMC: its anomaly may coincide with an ordering region, but the same response can also arise in crossover regimes.

\section{Models and ECMC dynamics}
The two interactions are

\begin{align}E_{\mathrm{H}}&=-J\sum_{\langle i,j\rangle}\mathbf{s}_i\cdot\mathbf{s}_j,\\ E_{\mathrm{RP}^{2}}&=-J\sum_{\langle i,j\rangle}(\mathbf{s}_i\cdot\mathbf{s}_j)^2.\end{align}
The spins are three-component unit vectors on periodic square lattices in two dimensions and periodic simple-cubic lattices in three dimensions. We denote the linear system size by $L$ and the total number of spins by $N$, with $N=L^2$ in two dimensions and $N=L^3$ in three dimensions. For the slab geometry, $N=L_xL_yL_z$, with periodic boundary conditions in all three directions. We set $J=k_{\mathrm B}=1$.
In the ECMC implementation, an active spin is rotated until one pair interaction reaches its event threshold, following the factorized continuous-spin construction of ECMC. Activity is then transferred to the corresponding neighbor, producing a directed sequence of lifting events. All results in Figs.~\ref{fig:heisenberg}--\ref{fig:size} were obtained by alternating the two fixed, orthogonal unit axes $\mathbf{v}_1=(1,1,0)/\sqrt{2}$ and $\mathbf{v}_2=(-1,1,0)/\sqrt{2}$ between successive chains, with chain length $\ell=0.1\pi N$. The chain length follows the convention used by Nishikawa \emph{et al.}~\citep{Nishikawa2015}. The event-angle construction for the $\mathrm{RP}^{2}$ interaction, including its branch selection, is summarized in Appendix~\ref{app:rp2event}. The fixed two-axis protocol defines the principal data set analyzed below. Appendix~\ref{app:protocol} tests the sensitivity of the anomaly to axis selection and chain length.

Following Ref.~\citep{Kimura2018}, we denote by $\mathbf{X}(t)$ the displacement of the lifting variable after $t$ lifting events, measured on the lattice with periodic-boundary crossings unwrapped. The active site and unwrapped displacement are carried continuously across chain boundaries. For each trajectory, the displacement is initialized as $\mathbf{X}(0)=0$, and the mean-square displacement is sampled at $t=N,2N,\ldots,50N$. Averaging over 1000 trajectories, we obtain the finite-window effective exponent from
\begin{equation}\log\left\langle |\mathbf{X}(t)|^2\right\rangle=\alpha\log t+\log D,\qquad \alpha=2/d_w.\end{equation}

The slope $\alpha$ and intercept $\log D$ are determined by ordinary least-squares regression, and the walk dimension is calculated as $d_w=2/\alpha$. The uncertainty $\sigma_\alpha$ is the standard error of the fitted slope obtained from the regression. It is propagated to the walk dimension as $\sigma_{d_w}=2\sigma_\alpha/\alpha^2$.

The quoted uncertainty therefore characterizes the log--log regression of the finite-window effective exponent rather than run-to-run variation. The anomaly location $T^*(L)$ is defined as the sampled temperature at which $d_w$ reaches its minimum, with no interpolation between temperatures. Consequently, $T^*(L)$ is a descriptive, grid-dependent quantity whose resolution is set by the temperature spacing. The finite-size summaries therefore show only extrema extracted at the sampled temperatures, without interpolation or extrapolation.

\section{Results}
\begin{figure*}[t]
\centering
\includegraphics[width=0.94\textwidth]{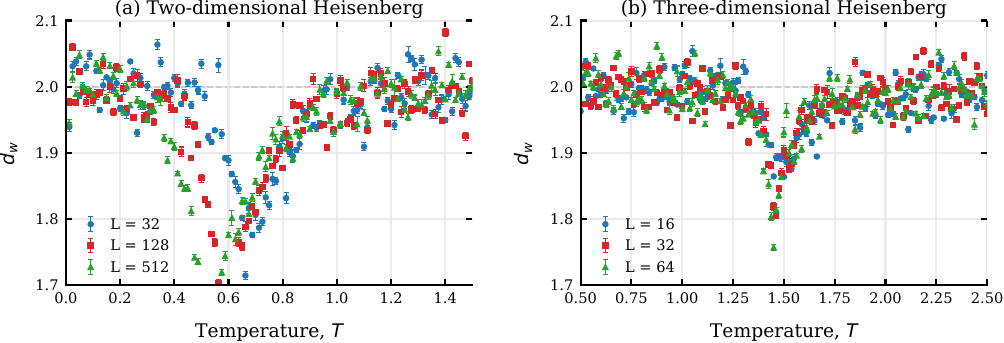}
\caption{Lifting-variable walk dimension in the (a) two-dimensional and (b) three-dimensional Heisenberg models. The dashed line marks normal diffusion, $d_w=2$.}
\label{fig:heisenberg}
\figalttext{Lifting-variable walk dimension in the two- and three-dimensional Heisenberg models.}
\end{figure*}

Figure~\ref{fig:heisenberg} compares the temperature dependence of the lifting-variable walk dimension in the two- and three-dimensional Heisenberg models using the same representation. In both cases, a pronounced departure from normal diffusion emerges toward lower temperatures and develops systematically with lattice size. The common occurrence of the anomaly is important because the equilibrium interpretations of the two systems differ: for the present normalization, the three-dimensional simple-cubic model has a conventional finite-temperature transition at $T_c=1.4429(1)$ \citep{Chen1993}, whereas the two-dimensional isotropic model does not exhibit conventional finite-temperature long-range order.

The two-dimensional result therefore rules out the strongest possible interpretation of the lifting anomaly. A minimum of $d_w$ cannot, by itself, be identified with a thermodynamic transition temperature. Instead, the lifting dynamics can develop strong directional persistence in a temperature region where finite systems develop large and rapidly varying correlated structures. The three-dimensional result remains consistent with an enhancement near an ordering region, but the two-dimensional counterpart demonstrates that the same dynamical signature is not unique to that setting.

The Heisenberg comparison thus separates the lifting anomaly from the existence of a conventional finite-temperature transition. The $\mathrm{RP}^{2}$ results then test whether this distinction between crossover-related and ordering-related lifting anomalies persists under a different interaction symmetry.

\begin{figure*}[t]
\centering
\includegraphics[width=0.94\textwidth]{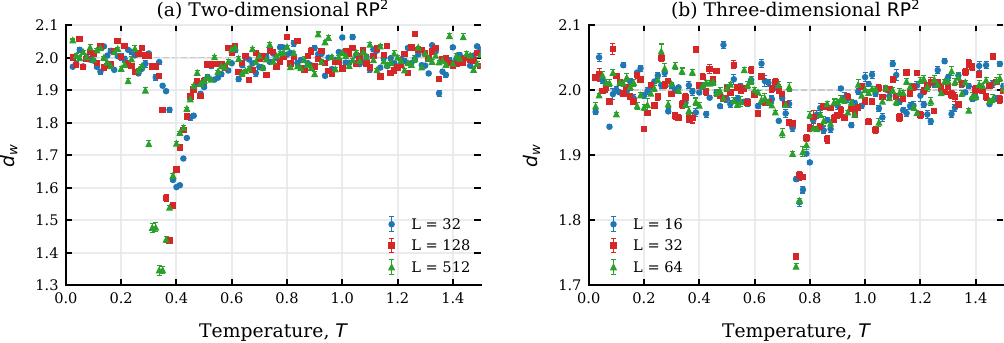}
\caption{Lifting-variable walk dimension in the (a) two-dimensional and (b) three-dimensional $\mathrm{RP}^{2}$ models. The dashed line marks normal diffusion, $d_w=2$.}
\label{fig:rp2}
\figalttext{Lifting-variable walk dimension in the two- and three-dimensional $\mathrm{RP}^{2}$ models.}
\end{figure*}

Figure~\ref{fig:rp2} places the two- and three-dimensional $\mathrm{RP}^{2}$ results on the same visual footing. At high temperature, $d_w$ remains close to the normal-diffusion value. Toward lower temperatures, each size develops a localized reduction of $d_w$, demonstrating enhanced persistence in the lifting trajectory. The feature is reproducible across successive system sizes rather than being produced by a single outlying data set. For the three-dimensional model, the nematic--isotropic transition occurs at $T_{\mathrm{NI}}=0.7488(4)$ in the present normalization, obtained by converting the standard {Lebwohl--Lasher} value \citep{Fabbri1986}.

The two-dimensional data show a strong dependence on system size. Earlier numerical studies interpreted related anomalies in terms of topological ordering or pseudocritical behavior \citep{Kunz1992,Mondal2003,Tomita2014}, whereas more recent analyses favor zero-temperature criticality with a strong finite-temperature crossover \citep{Diouane2021,Ueda2022,Burgelman2023}. The minimum becomes deeper over the available range, while its location $T^*(L)$ shifts toward lower temperatures as the system size increases. This combination is important: a deepening anomaly alone could be read as ordinary sharpening, whereas the simultaneous shift in $T^*(L)$ shows that the finite-size state sampled by the update is still evolving. We therefore describe the feature as a size-dependent collective crossover and avoid identifying the minimum with a thermodynamic critical temperature.

\begin{figure*}[t]
\centering
\includegraphics[width=0.94\textwidth]{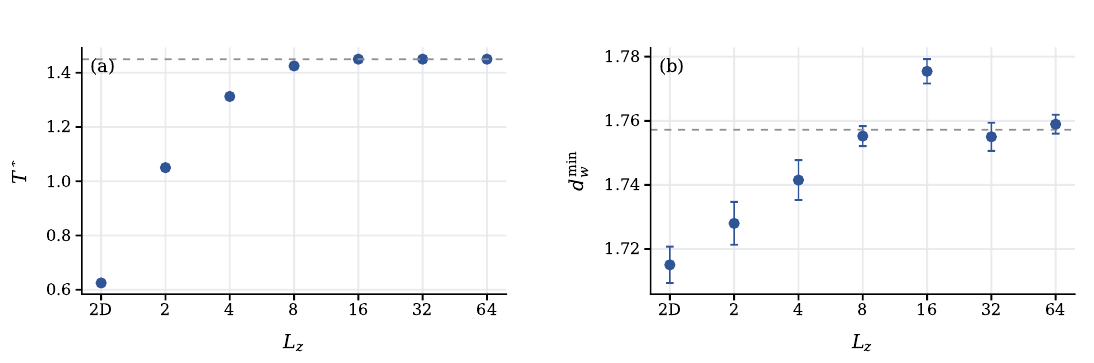}
\caption{Dimensional-crossover summary for the Heisenberg model at fixed in-plane size $L_x=L_y=64$. The leftmost marker is the strict two-dimensional $L=64$ result, followed by slabs with $L_z=2$, 4, 8, 16, 32, and 64. (a) Temperature $T^*$ of the strongest lifting anomaly. Because $T^*$ is selected from the sampled temperature grid, no statistical uncertainty is assigned. (b) Corresponding minimum walk dimension $d_w^{\min}$. Vertical error bars show the propagated regression uncertainty and may be smaller than the symbols. The dashed lines in both panels mark the corresponding independent three-dimensional $L=64$ values as bulk references.}
\label{fig:slab}
\figalttext{Dimensional-crossover summary for the Heisenberg model at fixed in-plane size $L_x=L_y=64$.}
\end{figure*}

Figure~\ref{fig:slab} summarizes the Heisenberg dimensional crossover using the strict two-dimensional $L=64$ result as the planar endpoint, followed by slabs with $L_z = 2$, 4, 8, 16, 32, and 64. The anomaly location $T^*$ shifts systematically toward the independent three-dimensional $L=64$ value as the slab thickness increases. The corresponding $d_w^{\min}$ rises from the planar value toward the three-dimensional reference, apart from a higher sampled value at $L_z=16$.

\begin{figure*}[t]
\centering
\includegraphics[width=0.94\textwidth]{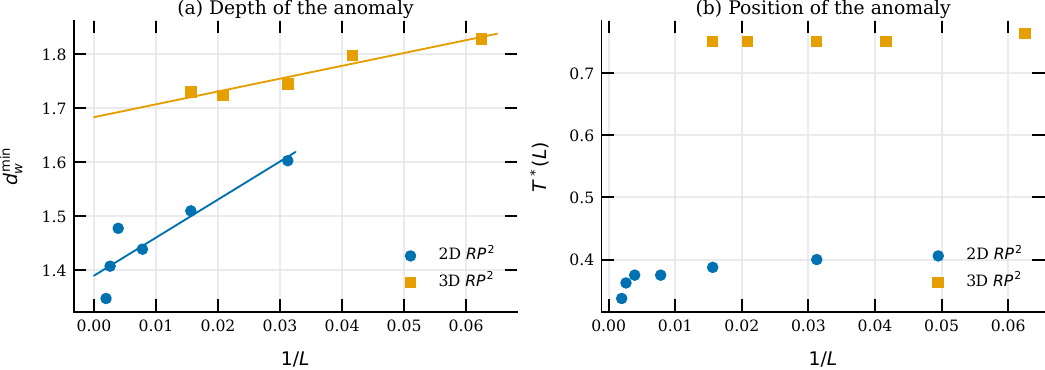}
\caption{Finite-size summaries of minimum walk dimension and anomaly temperature for the two- and three-dimensional $\mathrm{RP}^{2}$ models. The lines summarize the finite-size trends over the displayed ranges and are not used for extrapolation to the thermodynamic limit.}
\label{fig:size}
\figalttext{Finite-size summaries of minimum walk dimension and anomaly temperature for the two- and three-dimensional RP2 models.}
\end{figure*}

Figure~\ref{fig:size} summarizes the finite-size evolution of the anomaly in the two- and three-dimensional $\mathrm{RP}^{2}$ models. This representation enables direct comparison with the earlier XY-model analysis \citep{Kimura2018}. These finite-size data, however, do not establish a common linear asymptotic form, and the large-size three-dimensional points are also compatible with saturation. We therefore use Fig.~\ref{fig:size} to document finite-size evolution rather than to extrapolate thermodynamic-limit behavior.

\section{Mechanistic interpretation}
A persistent lifting trajectory requires successive events to preferentially transfer activity along a correlated path. This interpretation is related to reinforced-walk descriptions, in which the walk history or environment feeds back on subsequent motion. In a disordered environment, those transfers rapidly lose directional memory and the displacement approaches normal diffusion. When correlated spin structures extend over several sites, the update can retain directional memory over longer intervals, reducing the effective walk dimension below two \citep{Foster2009}.

Recent ECMC studies have further clarified how non-reversible transport relates to physical organization and microscopic interactions. Factor-field acceleration has been shown to depend on the ordering regime in higher-dimensional particle systems, indicating that collective organization can qualitatively alter ECMC transport \citep{Maggs2022}. The large-scale dynamics of one-dimensional ECMC has also been related to the true self-avoiding walk, with common large-scale behavior identified across a broad class of interactions \citep{Maggs2025}. A recent application to two-dimensional binary Lennard--Jones mixtures provides a complementary particle-system example: directional transfer of activity between successive target particles produces coordinated motion that is absent from the corresponding reversible factorized Metropolis dynamics, and this microscopic non-reversibility propagates to large-scale relaxation and coarsening behavior \citep{Patel2026}. More broadly, comparisons with Hamiltonian Monte Carlo show that lifted ECMC can move sampling beyond the diffusive regime and that its algorithmic dynamics can depend on parameters that drop out of equilibrium energy differences and gradients \citep{Krauth2027}. Together, these results indicate that ECMC transport can respond to collective order while also displaying universality across microscopic models. The present comparison shows that a pronounced lifting anomaly occurs in systems with a finite-temperature transition as well as in finite-size and dimensional crossovers. Its diagnostic scope is therefore broader than criticality alone.

The trajectory integrates many local interactions into a single dynamical observable, while extended correlations can arise in several thermodynamic settings. Superdiffusion therefore signals directionally persistent update propagation on the measured ECMC time scale without specifying a unique thermodynamic mechanism. The microscopic structures controlling this persistence and its relation to equilibrium correlation growth remain open questions.

In the two-dimensional Heisenberg model, the sampled anomaly shows an overall tendency to move toward lower temperature as $L$ increases. This tendency is qualitatively consistent with a finite-cutoff crossover governed by the zero-temperature fixed point, rather than evidence for a finite-temperature transition \citep{Burgelman2023,Yao2025}. It parallels tensor-network results in which the onset of scaling shifts toward zero temperature as the bond dimension is increased \citep{Burgelman2023}, and is compatible with equilibrium finite-size scaling in which the pseudocritical inverse temperature grows logarithmically with $L$ \citep{Yao2025}. The present temperature grid is too coarse to test the logarithmic $L$ dependence quantitatively.

The slab series provides a systematic link between the strict two-dimensional anomaly and the three-dimensional regime with a finite-temperature transition. As $L_z$ increases at fixed in-plane size, the anomaly location shifts systematically toward the independently simulated bulk three-dimensional value. This dimensional evolution is consistent with the interpretation that the lifting anomaly responds to changes in the spatial organization of correlated configurations, rather than being tied exclusively to either a zero-temperature fixed point or a finite-temperature critical point.

The interpretation also suggests a practical use within ECMC. Temperature regions with the strongest anomaly identify conditions under which lifting transport has the strongest directional persistence. Comparing $d_w$ with conventional equilibrium observables in this temperature region can reveal whether algorithmic transport and thermodynamic correlation growth track one another or separate.

\section{Conclusion}
Through a unified comparison of Heisenberg and $\mathrm{RP}^{2}$ spin models in two and three dimensions, we have clarified the interpretation of lifting-variable superdiffusion. The Heisenberg comparison establishes that a pronounced anomaly occurs both with and without a conventional finite-temperature transition. The Heisenberg dimensional-crossover series shows that the anomaly location moves toward the bulk three-dimensional value as the slab thickness increases, while the finite-size series reveal model- and dimension-dependent evolution in both interaction symmetries. Together, these results show that, under the fixed two-axis protocol studied here, the lifting-variable walk dimension $d_w$ responds broadly to collective spin organization. The occurrence and systematic evolution reported in Figs.~\ref{fig:heisenberg}--\ref{fig:size} constitute the principal result. Appendix~\ref{app:protocol} shows that the numerical depth of the anomaly also depends on the update protocol.

The results therefore broaden the interpretation of $d_w$: a pronounced minimum may accompany a thermodynamic transition, but it can also arise in strong finite-size and dimensional crossovers. Thus, $d_w$ is better regarded as a dynamical probe of correlated configurations encountered by the non-reversible update than as a transition-specific indicator. This interpretation reconciles the similar anomalies observed in two interaction symmetries, across two and three dimensions, and in systems with and without a conventional finite-temperature transition while preserving a clear boundary between algorithmic dynamics and equilibrium phase behavior.

\begin{appendices}
\section{Appendix A: Event-angle construction for the $\mathrm{RP}^{2}$ model}
\label{app:rp2event}

For each event chain, let $\mathbf{v}$ denote the unit rotation axis selected according to the prescribed axis protocol. A rotation matrix first maps $\mathbf{v}$ onto the $z$ axis. In this rotated frame, the active and neighboring spins are represented by spherical angles $(\vartheta_i,\varphi_i)$ and $(\vartheta_j,\varphi_j)$. The pair-event construction below is independent of how $\mathbf{v}$ is selected. At the level of the pair-event calculation, fixed-axis and random-axis implementations differ only in the axis-selection rule at the beginning of a chain. Defining
\begin{equation}
 J_1=\sin\vartheta_i\sin\vartheta_j,\qquad
 J_2=\cos\vartheta_i\cos\vartheta_j,
 \qquad \Delta\varphi=\varphi_i-\varphi_j,
\end{equation}
the pair projection and pair energy along a positive rotation of the active spin are
\begin{equation}
 q_{ij}(\Delta\varphi)=J_1\cos\Delta\varphi+J_2,
 \qquad E_{ij}(\Delta\varphi)=-J\left[J_1\cos\Delta\varphi+J_2\right]^2,
\end{equation}
with
\begin{equation}
 \frac{\mathrm dE_{ij}}{\mathrm d\Delta\varphi}
 =2JJ_1\sin\Delta\varphi\left(J_1\cos\Delta\varphi+J_2\right).
\end{equation}

For every neighboring pair factor, an independent exponential energy threshold is drawn as
\begin{equation}
 \Delta E_{ij}=-\frac{1}{\beta}\ln(1-u_{ij}),
 \qquad 0<u_{ij}<1,\qquad \beta=1/T.
\end{equation}
The analytical inverse for the event angle is selected according to the relative magnitudes and signs of $J_1$, $J_2$, and $J_1+J_2$, together with the current angular branch and the sign of $\mathrm dE_{ij}/\mathrm d\Delta\varphi$. In particular, the implementation distinguishes the three nontrivial regions
\begin{equation}
 \begin{split}
 &J_1>J_2,\quad J_1+J_2>0,\\
 &J_1>J_2,\quad J_1+J_2<0,\\
 &J_1<J_2,\quad J_1+J_2>0,
 \end{split}
\end{equation}
and chooses the appropriate inverse-cosine branch, $\arccos(\cdot)$ or $2\pi-\arccos(\cdot)$. In the remaining branch class, the implementation assigns no finite forward candidate to that pair factor.

For each branch class, the coupling $J$ and the spin-dependent geometric factors are collected into the branch-dependent energy scale
\begin{equation}
J_p=
\begin{cases}
2J\left(J_1^2+J_2^2\right),
 & J_1>J_2,\; J_1+J_2>0,\\
-4JJ_1J_2,
 & J_1>J_2,\; J_1+J_2<0,\\
4JJ_1J_2,
 & J_1<J_2,\; J_1+J_2>0.
\end{cases}
\end{equation}
Here $J_p$ is not an additional coupling constant; it equals the positive pair-energy increment accumulated over one complete angular period in the corresponding branch class. Thresholds exceeding this periodic increment are handled analytically by evaluating
\begin{equation}
 n=\left\lfloor\frac{\Delta E_{ij}}{J_p}\right\rfloor,
 \qquad
 \Delta E_{ij}^{\mathrm{rem}}=\Delta E_{ij}\bmod J_p,
\end{equation}
solving the inverse problem for the remainder within one period, and adding $2\pi n$ to the resulting angle. This step permits an event threshold to span multiple revolutions without a numerical angular search.

The procedure is applied independently to the four nearest neighbors in two dimensions and to the six nearest neighbors in three dimensions. The active spin is rotated through the smallest candidate event angle, after which the lifting variable is transferred to the corresponding neighbor. The same pair-event routine and branch construction are used in the two- and three-dimensional $\mathrm{RP}^{2}$ simulations and apply irrespective of whether the chain axis is chosen from a fixed set or selected randomly.

\section{Appendix B: Protocol and chain-length dependence}
\label{app:protocol}

Figures~\ref{fig:heisenberg}--\ref{fig:size} use the fixed two-axis protocol with $\ell=0.1\pi N$, corresponding to $c=0.1$ in $\ell=c\pi N$. For the three-dimensional Heisenberg model at $L=32$, the fixed-axis and random-axis data both include $c=0.1$, allowing the axis-selection rule to be compared at a common chain length. This comparison isolates the axis-selection rule provided that the remaining simulation and analysis conditions are matched. Additional random-axis calculations at $c=0.5,1.0,1.5,2.0,2.5,$ and $3.0$ separately probe chain-length dependence within the random-axis implementation. The walk dimension was obtained using the same finite-window log--log regression as in the main analysis.

\begin{figure*}[t]
\centering
\includegraphics[width=0.94\textwidth]{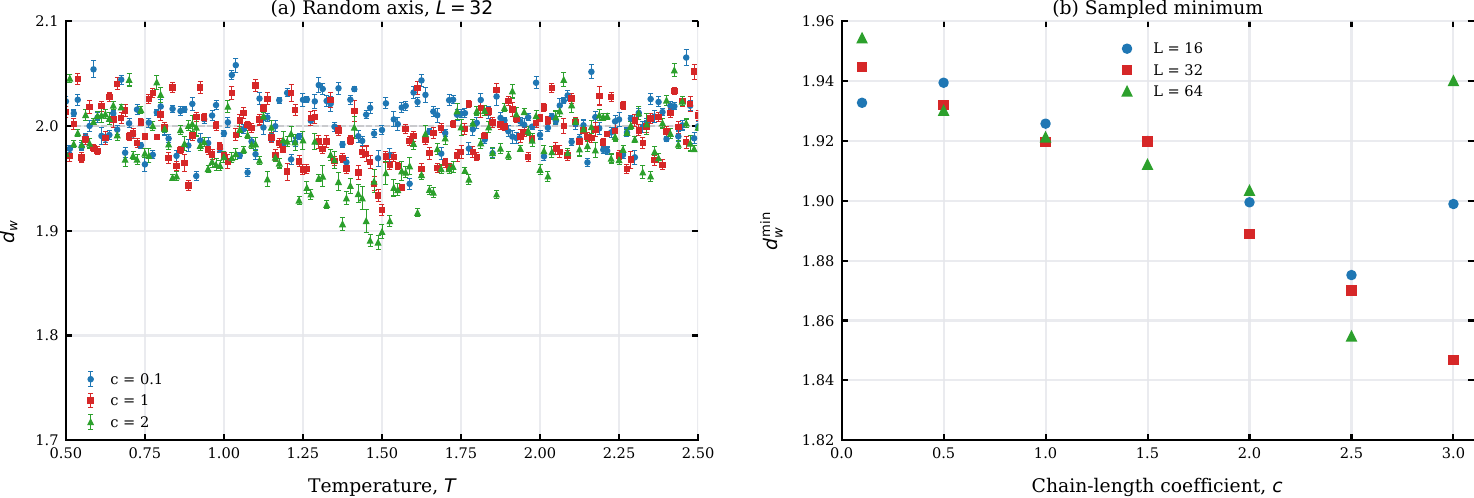}
\caption{Random-axis and chain-length check for the three-dimensional Heisenberg model. (a) Temperature dependence of $d_w$ for $L=32$ at $c=0.1$, 1, and 2, with $\ell=c\pi N$. Points show the sampled temperatures without connecting lines; the dashed line marks normal diffusion, $d_w=2$. (b) Lowest measured value of $d_w$ over the available temperature grid versus $c$ for $L=16$, 32, and 64. These values are selected without fitting or interpolation and do not necessarily identify a resolved interior minimum.}
\label{fig:randomc}
\figalttext{Two-panel random-axis check for the three-dimensional Heisenberg model. The left panel shows walk dimension versus temperature for size 32 and chain-length coefficients 0.1, 1, and 2. The right panel shows the lowest measured walk dimension on the available temperature grid versus chain-length coefficient for sizes 16, 32, and 64.}
\end{figure*}

Figure~\ref{fig:randomc}(a) shows that, under random-axis selection for $L=32$, the reduction of $d_w$ near the ordering region is weak at $c=0.1$ and becomes clearly resolved at $c=1$ and 2. Figure~\ref{fig:randomc}(b) shows the lowest sampled value of $d_w$ over the available temperature grid. This value generally decreases with $c$ up to $c=2.5$, but the trend is not maintained at $c=3$: in the corresponding $d_w(T)$ profiles, the feature is weak for $L=16$, remains localized for $L=32$, and is not resolved near the ordering region for $L=64$. For $L=16$ and 64, the $c=3$ points therefore reflect unresolved grid minima rather than robust estimates of the anomaly depth.

At the common value $c=0.1$, the fixed-axis and random-axis results also differ, indicating sensitivity to the axis-selection rule in addition to the chain-length dependence above. Quantitative comparisons in Figs.~\ref{fig:heisenberg}--\ref{fig:size} are therefore restricted to the common fixed two-axis protocol.
\end{appendices}

\section{Conflicts of interest}
The authors declare that they have no competing interests.

\section{Funding}
The authors received no specific funding for this work.

\section{Data availability}
The data underlying this article will be shared on reasonable request to the corresponding author.

\section{Author contributions statement}
K.K. conceived the study, performed the simulations and analysis, and prepared the initial manuscript. S.H. contributed to interpretation and reviewed the manuscript. Both authors approved the final manuscript.

\section{Acknowledgments}
The authors thank colleagues and conference participants for valuable discussions on the preliminary results. They also acknowledge the research environment provided by Kyoto University during the early stages of this work. 
The authors used Microsoft 365 Copilot (Think deeper mode; accessed via Microsoft 365 during manuscript preparation in 2026) to assist with drafting and language editing. The authors directed the usage and critically reviewed and verified all AI-assisted outputs, taking full responsibility for the final manuscript.

\bibliographystyle{oup-plain}

\bibliography{references}

\end{document}